\documentclass[twocolumn]{aastex701}

\begin{document}

\title{Stellar Ages from {\it CIGALE} SED Fits of High-$z$ {\it JWST} Galaxies without a Cosmological Prior}

\author{M. L\'opez-Corredoira$^{1,2}$, C. M. Guti\'errez}
\affiliation{Instituto de Astrofisica de Canarias, E-38205 La Laguna, 
Tenerife, Spain}
\affiliation{Departamento de Astrofisica, Universidad de La Laguna, E-38206 
La Laguna, Tenerife, Spain}

\email[show]{martin@lopez-corredoira.com}

\begin{abstract}
Our previous SED (Spectral Energy Distribution) fitting with our own codes for $z\gtrsim 6$ JWST galaxies 
indicated possible ages larger than the age of the Universe. Other analyses using public codes 
did not find this tension, but they cannot be used directly as cosmological tests because public codes are constrained to give ages
compatible with the standard cosmology.

Here we carry out SED fits with the {\it CIGALE} package. We use a trick to avoid the internal constraint on ages:
converting the SED of galaxies into the equivalent $F_\lambda$ for a much lower redshift. 
From 21 galaxies, six of them give ages older than the Universe within 95\% CL, with a probability equal to $7\times 10^{-4}$ (equivalent to a 3.2$\sigma$ 
tension) in the oldest one. On weighted average for the 21 galaxies, the tension increases to 4.7$\sigma$.
\end{abstract}



\section{Introduction}

Some SED (Spectral Energy Distribution) 
fitting of JWST galaxies with V-shaped $F_\lambda (\lambda )$ at $z>6$ carried out by \citet{Lop24,Lop26} (hereafter L24, L26 respectively)
gave average ages of their oldest stellar population of 0.9-2.4 Gyr (95\% CL) and 0.43-1.25 Gyr (95\% CL), respectively, whereas
the age of the $\Lambda $CDM Universe at their corresponding average redshift is 0.6-0.7 Gyr.
L26 is more precise and gives some corrections to the L24 calculations, also with a larger sample of galaxies, obtaining a lower average age, though with high probability of some galaxies being older than the Universe, within up to 4.7$\sigma $.
Similar conclusions were also independently obtained by \citet{Ste24,Mar25}.

However, the vast majority of the literature on SED fitting applied to JWST high-$z$ galaxies 
by many other teams gives much younger ages, always compatible with being younger than the $\Lambda $CDM Universe.
Instead of old populations to explain their red colors and Balmer break, they point
to significant amounts of dust surrounding the old population (and not around the young population, which is unphysical
as remarked by L24) or to exotic and unconventional combinations of dust extinction laws never observed (see L26, Sect. 3.1), or including dominant AGN components incompatible with observations at other wavelengths or with the observation of strong Balmer breaks (L26). In any case, the main argument to support these galaxies being younger than
the age of the Universe is that they can produce good SED fits with their models.
But there is a problem with these fits: they mostly derive from 
an algorithm that does not allow the use of stellar ages older than the age of the $\Lambda $CDM Universe at a given redshift.

L24, L26 results used two (old+young) stellar populations with the GALAXEV stellar population synthesis model 
(highly tested in the local Universe), emission lines associated with HII regions, and standard AGN, interstellar dust extinction and intergalactic extinction from neutral hydrogen. Similar results were also obtained with the {\it LePhare} package modified to allow any age of stellar populations (L24, Appendix C). Here we will use another software to do the SED fitting of the galaxies: Code Investigating GALaxy Emission ({\it CIGALE}: \citet{Yan22}).

\section{{\it CIGALE} SED Fits}

We take the list of 31 galaxies used for the analysis by L26 (including the 13 galaxies used by L24) and
select those with photometric/spectroscopic redshift with error (1$\sigma$) $<5$\%. 
There are 21 galaxies with this criterion.
In order to avoid a SED fitting with the
constraint of ages younger than the $\Lambda $CDM Universe at a given $z$, as originally implemented in {\it CIGALE}, there are two options: either modifying the code, or moving the SED to a much lower redshift. We adopt the second option: we calculate the fluxes at $z=0.2$ (where the $\Lambda $CDM Universe is $>11$ Gyr old, so CIGALE allows stellar ages within
$<11$ Gyr):
$F_\nu(\lambda _{z=0.2})=F_\nu(\lambda _{\rm obs})(\lambda )\frac{1.2\,d_L(z)^2}{(1+z)\,d_L(0.2)^2}$, $\lambda _{z=0.2}=\lambda _{\rm obs}\frac{1.2}{1+z}$, where $d_L(z)$ is the luminosity distance. We only consider photometry with $\lambda _{\rm rest}>1216$ \AA , to avoid the zone
where the transmission is affected by intergalactic absorption, absent at $z=0.2$.

{\it CIGALE} libraries include 603 filters: 402 mid-wide and 201 narrow ones. 
We only use the 402 mid or wide filters covering any wavelength; 
narrow ones are not suitable because they are
too sensitive to the presence of emission lines, and thus very sensitive to small errors in redshift, and moreover JWST uses only mid-wide ones.
We make the approximation of attributing each $F_\nu(\lambda _{z=0.2})$ to the filter
with the closest wavelength to $\lambda _{z=0.2}$. Numerical experiments showed that
the difference in SED fits with respect to use original JWST filters shifted to $z=0.2$ is negligigle.

We introduce these $F_\nu(\lambda _{z=0.2})$ (in mJy) into the {\it CIGALE} SED fitting algorithm for each of the 21 galaxies,
including as parameters: sed modules = sfhdelayed (sfr\_A=1.0; several values for tau\_main=30-12000 Myr, 
age\_main=1-11000 Myr, tau\_burst=5-200 Myr, age\_burst=1-1000 Myr, f\_burst=0-0.1), 
stellar populations: bc03 (imf=0; separation\_age=10; several values for metallicity=0.004-0.020), 
nebular emission (log U=-2.0; zgas=0.02; ne=100; f\_esc=0.0; f\_dust=0.0; lines\_width=300.0),
dust attenuation: dust\_modified\_starburst (E\_BV\_lines=0.3; 
E\_BV\_factor=0.44; uv\_bump\_amplitude=0.0; 
powerlaw\_slope=0.0; Ext\_law\_emission\_lines=1; Rv=3.1; AGN: skirtor2016 
(t=7; pl=1.0; q=1.0; oa=40; R=20; Mcl=0.97; i=70; disk\_type=1; 
delta=0.0; lambda\_fracAGN=0/0; law\_N=1; EBV=0.0;
temperature=100.0; emissivity=1.6; several values for frac\_AGN=0-0.95). The number of free parameters is 7.
We derive the ages of the oldest populations (age\_main: $t_{\rm old}$) and their corresponding error bars by assuming
a maximum likelihood probability proportional to $\exp(-\chi^2/2)$, where $\chi^2$ is the best fit
for each age. 

Results: From 21 galaxies, six of them (C-13050, C-35300, J-0210600, J-0211388, J-1004685, J-1032447) 
have $t_{\rm old}>age_{Univ.\Lambda CDM}$ within 95\% CL. The most significant tension is
for J-0211388 ($z=8.38$, $age_{Univ.\Lambda CDM}$=0.59 Gyr) with $t_{\rm old}=6.2_{-4.3}^{+4.5}$ Gyr (95\% CL);
probability of $t_{\rm old}<age_{Univ.\Lambda CDM}$ equal to $7\times 10^{-4}$ (equivalent to a 3.2$\sigma $ tension).
Fig. \ref{Fig:J-0211388} shows the best fit of this galaxy J-0211388 with free $t_{\rm old}<11$ Gyr, and
with the constraint $t_{\rm old}<0.7$ Gyr. The second fit is much worse within $\lambda _{z=0.2}\gtrsim 1$ $\mu $m. Neither AGN nor extinction are enough to compensate for the excess of reddening when the stellar populations are younger than $age_{Univ.\Lambda CDM}$.

The remaining 15 galaxies have wider age ranges compatible with the SED, and they allow values lower or higher
than $age_{Univ.\Lambda CDM}$ within 95\% CL.
On weighted average (following the procedure of L24, Appendix B),
$t_{\rm old}=2.6\pm 0.7$ Gyr (95\% CL), with a tension of 4.7$\sigma $ for being lower than the average age of
the Universe (0.7 Gyr) for these galaxies.
The numbers for each galaxy SED fit are compatible with those obtained by L26 within their very large 
error bars, though trending on average toward larger ages with CIGALE.

\begin{figure}
\vspace{0cm}
\centering
\includegraphics[width=9cm]{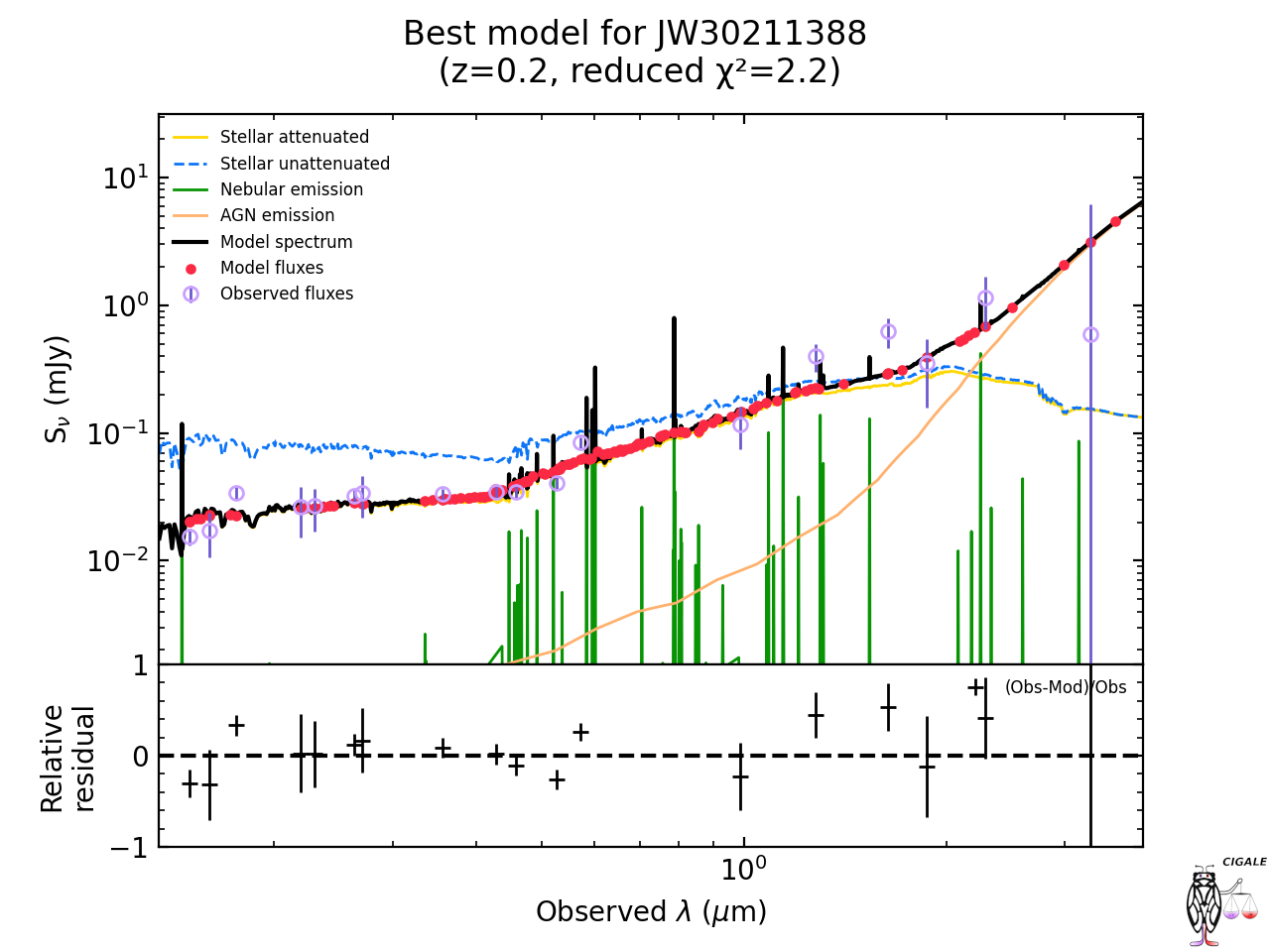}
\vspace{1cm}
\includegraphics[width=9cm]{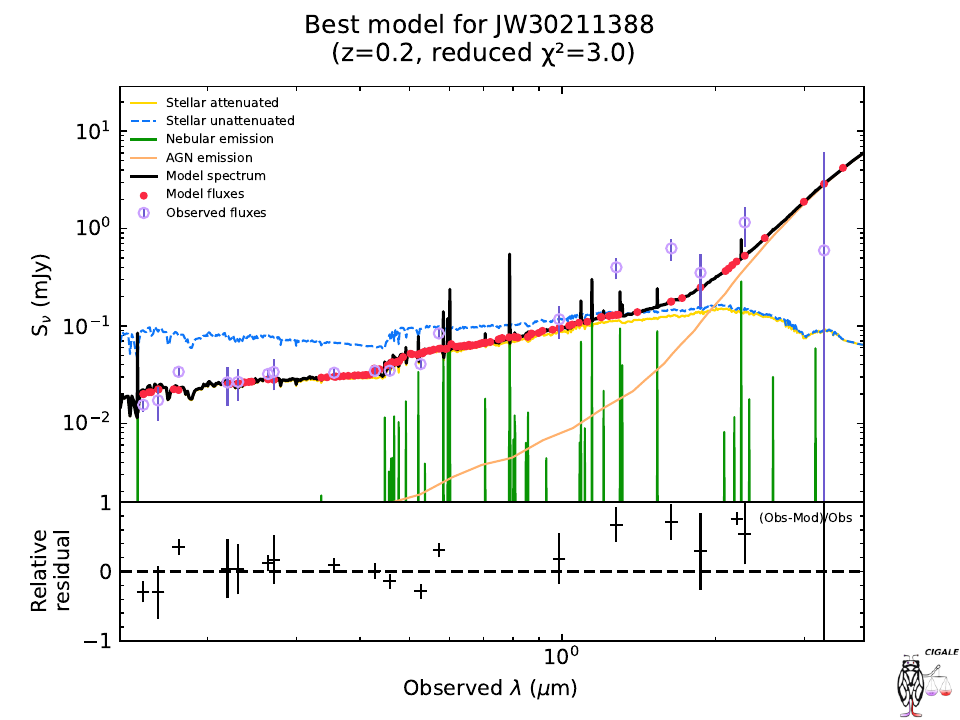}
\vspace{.2cm}
\caption{CIGALE SED fits of the galaxy J-0211388 moved to $z=0.2$: 
top panel without constraint on ages and best fit 
for $t_{\rm old}=10$ Gyr;
bottom panel best fit with the constraint $t_{\rm old}\le 0.7$ Gyr.}
\label{Fig:J-0211388}
\end{figure}

\section{Conclusions}

Two conclusions may be derived from this analysis:
\begin{enumerate}
\item We corroborate the qualitative conclusions reached by L24, L26 for the same galaxies
using a different software for SED fits with different models: there
are tensions on average and for some individual galaxies to make them compatible with stellar populations younger than
the age of the Universe.
\item Many other analyses in the literature, particularly using CIGALE SED fits, offer ages lower than the age of the Universe
because the algorithm forbids the opposite thing. The way to correctly carry out a cosmological test is either by changing
the code to allow any age in the fit, 
or by moving the galaxies to a much lower redshift with the same SED shape.
\end{enumerate}

Many issues can be discussed regarding possible systematic errors of the models.
The above results may not be enough to consider that there are galaxies older than the age of the Universe 
(thus $\Lambda $CDM cosmology would be a wrong model). Other independent analyses different from SED fitting are necessary to
confirm this. Nonetheless, at present, so far, we cannot exclude this possibility: there is no demonstration that high-$z$ galaxies are always
younger than the age of the Universe.
\\

{\bf Acknowledgements:}
This work is part of grant CEX2025-001609-S, awarded to the Instituto de Astrof\'\i sica de Canarias 
under the Severo Ochoa Centre of Excellence program and funded by MICIU/AEI/10.13039/501100011033.

\appendix

\section{Supplementary information (only for the arXiv version)}

\begin{table}[htb]
\caption{Twenty-one galaxies used in this paper: redshift (error is given in photom. redshift, 95\% CL; otherwise, it is 
spectroscopic), number of photometric points with $\lambda _{\rm rest}>1216$ \AA \ ($N)$, $\chi^2$ of the best fit,
age (Gyr) of the oldest population (95 \% CL) with these fits of CIGALE and with the previous fits by L26.}
\begin{center}
\begin{tabular}{cccccc}
Galaxy ID & z & $N$ & $\chi ^2$ & $\log _{10}[{\rm age_{\rm old,CIGALE}}{\rm(Gyr)}]$ & $\log _{10}[{\rm age_{\rm old,L26}}{\rm(Gyr)}]$ 
\\ \hline
C-11184   & $6.68^{+0.05}_{-0.08}$ & 9 & 3.5 &  $-0.22_{-0.73}^{+1.23}$ & $0.27^{+0.77}_{-1.01}$  \\
C-13050  & $5.62$  &    8 & 17.8  &    $0.64_{-0.55}^{+0.38}$  & $0.08^{+0.96}_{-2.38}$  \\ 
C-14924   & $8.35$  &   9 & 13.7   &      $0.75_{-0.91}^{+0.28}$  & $0.62^{+0.42}_{-0.74}$  \\ 
C-16624   & $8.56^{+0.56}_{-0.45}$ & 6 & 5.6 &  $-0.01_{-0.83}^{+1.00}$ & $-0.06^{+1.06}_{-2.24}$ \\     
C-28984  & $7.09$  &    7 &  5.2  &   $0 .49_{-0.61}^{+0.52}$  & $0.15^{+0.89}_{-1.20}$  \\
C-35300  & $7.77$   &   7 &  6.8  &        $0.46_{-0.60}^{+0.55}$  & $-0.12^{+1.13}_{-2.18}$ \\
C-38094  & $6.98$  &    9 &  12.6  &         $0.52_{-0.93}^{+0.51}$  & $-0.18^{+1.02}_{-0.51}$ \\
C-39575  & $7.99$  &    7 &  10.5  &       $0.20_{-1.13}^{+0.80}$  & $-0.18^{+1.15}_{-2.12}$ \\ \hline
J-0165305  & $7.36^{+0.12}_{-0.19}$ & 13 & 48.6  & $-0.12_{-0.84}^{+1.08}$ & $-0.07^{+1.11}_{-2.23}$ \\ 
J-0204022  & $6.99^{+0.44}_{-0.15}$ & 20 & 35.8  & $-0.08_{-0.82}^{+1.06}$ & $-0.72^{+1.67}_{-1.59}$ \\
J-0210600  & 6.31  &  26 & 101.9 &                 $0.49_{-0.46}^{+0.52}$  & $0.11^{+0.93}_{-2.41}$  \\ 
J-0211388  & 8.38  &  20 &  37.4 &              $0.79_{-0.52}^{+0.24}$  & $0.63^{+0.41}_{-2.93}$  \\ 
J-0214552  & $5.67^{+0.36}_{-0.08}$ & 22 & 35.6 &   $0.43_{-0.88}^{+0.59}$  & $-1.60^{+2.64}_{-0.70}$ \\ 
\hline 
J-1001830  & 6.67 & 13 & 12.0  &  $-0.14_{-0.81}^{+1.12}$ & $-0.31^{+1.29}_{-1.99}$ \\
J-1004685   & 7.42  & 14 &  9.4   &         $0.55_{-0.52}^{+0.48}$  & $-0.35^{+1.38}_{-0.73}$ \\
J-1010260  & 8.28  &  13 & 15.7    &           $0.16_{-3.10}^{+0.85}$  & $0.37^{+0.68}_{-2.67}$  \\ 
J-1010816  & 6.76  &  16 &  19.1   &            $0.40_{-0.54}^{+0.61}$  & $0.40^{+0.59}_{-0.64}$  \\
J-1032447  & 7.09  &  15 &  26.4   &            $0.29_{-0.36}^{+0.61}$  & $0.12^{+0.92}_{-2.42}$  \\
J-1042550 & $7.21^{+0.32}_{-0.13}$ & 10 &  20.2 &  $-0.18_{-0.50}^{+1.14}$ & $0.11^{+0.93}_{-2.41}$  \\
J-1043804 & $5.71^{+0.36}_{-0.12}$ & 13 & 53.9   &  $0.56_{-1.04}^{+0.44}$  & $-0.66^{+1.43}_{-1.64}$ \\
J-1050323 & $6.90^{+0.03}_{-0.05}$ & 13 & 17.5   &  $0.08_{-0.50}^{+0.92}$  & $0.98^{+0.06}_{-0.39}$  \\ 
\hline \hline
\end{tabular}
\end{center}
\label{Tab:bestfits}
\end{table}

\begin{figure}
\vspace{0cm}
\centering
\includegraphics[width=14cm]{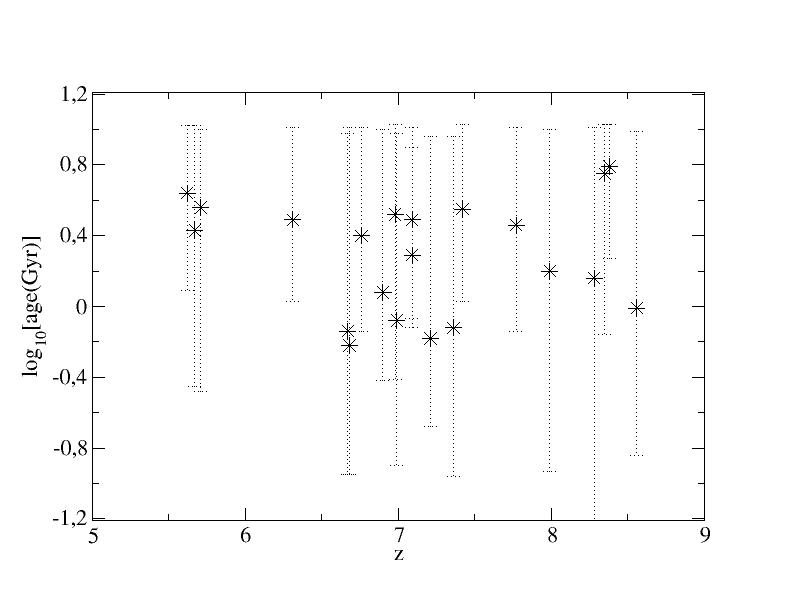}
\vspace{1cm}
\caption{Best CIGALE fit age (with errors within 95\% CL) vs. redshift.}
\label{Fig:J-0211388}
\end{figure}

\end{document}